\documentclass[11pt,a4paper]{article}
\usepackage[T1]{fontenc}
\usepackage{lmodern}
\usepackage[top=21mm,bottom=21mm,left=24mm,right=24mm]{geometry}
\usepackage{amsmath,amssymb,amsthm,booktabs}
\usepackage[hidelinks]{hyperref}
\usepackage{microtype}
\usepackage{tikz}
\usetikzlibrary{arrows.meta,automata}
\usepackage{orcidlink}

\newtheorem{theorem}{Theorem}
\newtheorem{lemma}[theorem]{Lemma}
\newtheorem{claim}[theorem]{Claim}
\newtheorem{proposition}[theorem]{Proposition}
\newtheorem{corollary}[theorem]{Corollary}
\newcommand{\Lang}{\mathcal L}
\newcommand{\ind}{\operatorname{ind}}
\newcommand{\roof}{\operatorname{roof}}
\newcommand{\PRIME}{\textup{\textsc{Prime-DFA}}}
\newcommand{\SYNC}{\textup{\textsc{Sync-Into-Subset}}}
\newcommand{\bang}{\mathtt{!}}
\newcommand{\PSPACE}{\ensuremath{\mathsf{PSPACE}}}
\newcommand{\expspace}{\ensuremath{\mathsf{EXPSPACE}}}

\title{From synchronization to primality testing - DFA primality is PSPACE-hard}
\author{
    Jakub Ruszil\,\orcidlink{0000-0002-0659-2575}\\[4pt]
    \small\href{mailto:jakubruszil@gmail.com}
    {\texttt{jakubruszil@gmail.com}}
}
\date{}

\begin{document}
\maketitle

\begin{abstract}
We give a reduction from the binary \SYNC{} problem to deciding whether a deterministic finite automaton is prime with respect to intersection thus improving the recent Spenner \cite{S26} (ICALP 2026) result. 
\end{abstract}

\section{Preliminaries}
All automata in this paper are deterministic and complete. For a DFA $A$, let $\ind(A)$ denote the number of states of its minimal equivalent DFA. Following Kupferman and Mosheiff~\cite{KM15}, a DFA $A$ is \emph{composite} if there exist DFAs $B_1,\ldots,B_t$, each of index strictly smaller than $\ind(A)$, such that
\[
   \Lang(A)=\bigcap_{i=1}^{t}\Lang(B_i).
\]
Otherwise, $A$ is \emph{prime}. The problem of deciding primality is denoted by \PRIME{}. Kupferman and Mosheiff~\cite{KM15} established an \expspace{} upper bound, and Spenner~\cite{S26} subsequently proved NP-hardness.

For a DFA $A$ of index $n\geq 2$, define
\begin{align*}
 \alpha(A)&=\{B:\ind(B)<n,\ \Lang(A)\subseteq\Lang(B)\},\\
 \roof(A)&=\bigcap_{B\in\alpha(A)}\Lang(B),\\
 W(A)&=\roof(A)\setminus\Lang(A).
\end{align*}
The elements of $W(A)$ are called \emph{primality witnesses}. Since, up to language equivalence, there are only finitely many DFAs of index less than $n$ over a fixed finite alphabet, $A$ is prime if and only if $W(A)\neq\varnothing$ (see~\cite{KM15} for the details, also the $\roof$ definition is given there).

It will be convenient to work with the complement $C=\overline A$. For any word $w$, complementation gives
\begin{equation}\label{eq:dual}
 w\in W(A)\iff w\in\Lang(C)\text{ and no DFA }B\text{ with }|Q_B|<n
 \text{ satisfies }\quad
 w\in\Lang(B)\subseteq\Lang(C).
\end{equation}
Here and below, the automata in a language inclusion have the same alphabet. We use $|Q_B|$ rather than $\ind(B)$ in~\eqref{eq:dual}, since every smaller-index language has a smaller minimal DFA.

The following proposition will be used to construct automata recognizing sublanguages of the language of a given DFA.

\begin{proposition}\label{prop:deletion}
Let $E=(T,\Sigma,\tau,t_0,G)$ be a DFA with a rejecting sink $s$, and let $q\in T\setminus\{t_0,s\}$. Let $E^{(-q)}$ be the automaton obtained from $E$ by deleting $q$, redirecting every transition from a remaining state into $q$ to $s$, and restricting the accepting set to $T\setminus\{q\}$. Then $E^{(-q)}$ has $|T|-1$ states, $\Lang(E^{(-q)})\subseteq\Lang(E)$ and $\Lang(E^{(-q)}) = \{w \in \Lang(E) : \forall_{w'\text{ prefix of } w}\;\tau(t_0,w') \neq q\}$.
\end{proposition}
\begin{proof}
For every word $w\in\Sigma^*$, either the run of $E$ on $w$ visits $q$ or it does not. In the former case, at the first transition into $q$ in $E$, the run of $E^{(-q)}$ enters the rejecting sink $s$, so $E^{(-q)}$ rejects $w$. In the latter case, the runs of both automata on $w$ coincide and hence $E^{(-q)}$ accepts $w$ if and only if $E$ accepts $w$. Thus the proposition holds.
\end{proof}

\section{The reduction}
\begin{theorem}\label{thm:main}
\PRIME{} is \PSPACE-hard under polynomial-time many-one reductions, even for minimal DFAs over a fixed alphabet of size five.
\end{theorem}

We reduce from \SYNC{}, which is \PSPACE-complete even over a binary alphabet (see~\cite[Theorem~4]{BerlinkovFS2018}). An instance consists of a deterministic complete semiautomaton $D=(Q,\{a,b\},\delta)$ and a subset $S\subseteq Q$. The question is whether the language
\[
 \mathcal S(D,S)=\{x\in\{a,b\}^*: \delta(Q,x)\subseteq S\}
\]
is nonempty, where $\delta(Q,x)=\{\delta(p,x):p\in Q\}$.

\subsection{Construction}
Write $Q=\{p_1,\ldots,p_m\}$ and assume $m\geq 2$ without loss of generality (one-state instances can be duplicated). Set
\[
 \Gamma=\{a,b,c,e,\bang\},\qquad
 \Gamma_0=\Gamma\setminus\{\bang\},\qquad
 R=Q\mathbin{\dot\cup}\{h_0,h_1,q_+,q_-\}.
\]
We construct the DFA $C=(R,\Gamma,\eta,p_1,F)$, where
\[
 F=(Q\setminus S)\cup\{q_+\}.
\]
The transition function $\eta$ is defined as follows:
\begin{itemize}
    \item For every $p\in Q$ and $\sigma\in\{a,b\}$,
    we set $\eta(p,\sigma)=\delta(p,\sigma)$.
    Moreover, $\eta(r,\sigma)=r$ for every
    $r\in R\setminus Q$ and $\sigma\in\{a,b\}$.

    \item The letter $c$ induces a path through all the states
 of $Q$ to $h_0$. More precisely,
    $\eta(p_i,c)=p_{i+1}$ for $1\leq i<m$,
    $\eta(p_m,c)=h_0$, and
    $\eta(h_0,c)=\eta(h_1,c)=q_+$.

    \item The letter $e$ maps all states of $Q$ to $h_0$,
    that is, $\eta(p,e)=h_0$ for every $p\in Q$.
    Furthermore, $\eta(h_0,e)=h_1$ and
    $\eta(h_1,e)=q_+$.

    \item For every $\sigma\in\Gamma\setminus\{\bang\}$,
    we set $\eta(q_+,\sigma)=q_+$.

    \item Finally, $\eta(r,\bang)=q_-$ for every $r\in R$,
    and $\eta(q_-,\sigma)=q_-$ for every $\sigma\in\Gamma$.
\end{itemize}

The target instance of the reduction is the automaton
$A=\overline{C}$, obtained from $C$ by complementing
its accepting set.

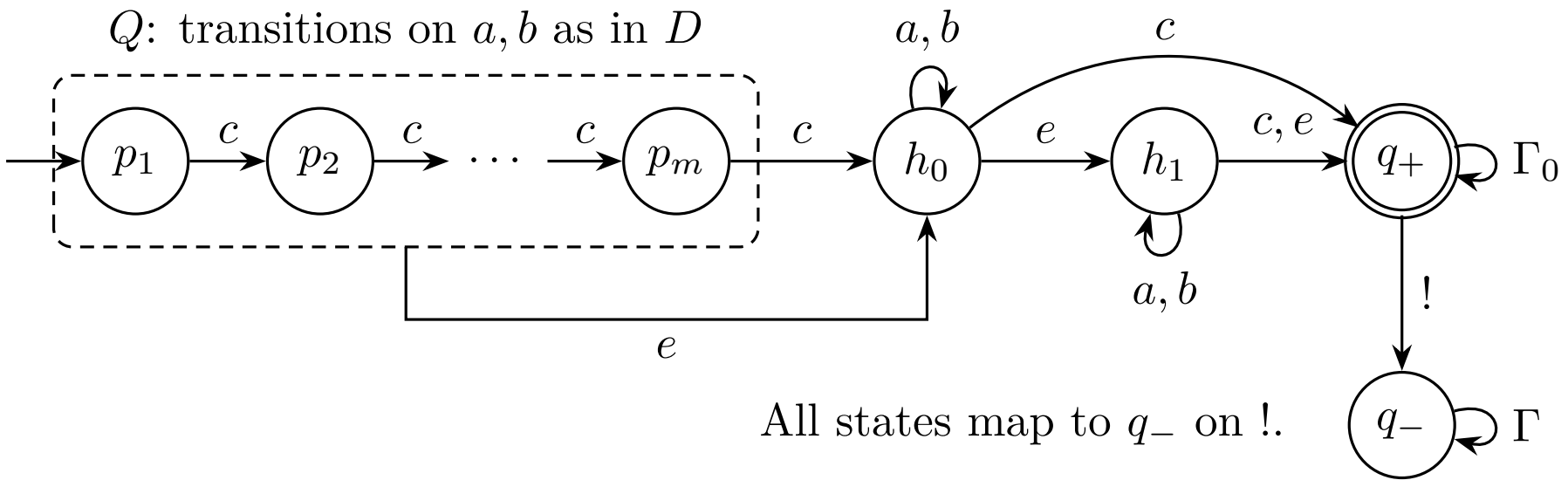
\begin{figure}[htbp]
\centering
\begin{tikzpicture}[
    >=Stealth, ->, semithick,
    st/.style={circle,draw,minimum size=8mm,inner sep=0pt},
    every node/.style={font=\small},
    x=1cm,y=1cm]
  \draw[densely dashed,rounded corners] (-.62,-.65) rectangle (4.72,.65);
  \node[anchor=south] at (2.05,.69) {$Q$: transitions on $a,b$ as in $D$};
  \node[st] (p1) at (0,0) {$p_1$};
  \node[st] (p2) at (1.4,0) {$p_2$};
  \node (dots) at (2.75,0) {$\cdots$};
  \node[st] (pm) at (4.1,0) {$p_m$};
  \node[st] (h0) at (6,0) {$h_0$};
  \node[st] (h1) at (7.8,0) {$h_1$};
  \node[st,double,double distance=1.1pt] (qp) at (9.6,0) {$q_+$};
  \node[st] (qm) at (9.6,-2) {$q_-$};
  \draw (-.98,0) -- (p1);
  \draw (p1) -- node[above] {$c$} (p2);
  \draw (p2) -- node[above] {$c$} (dots);
  \draw (dots) -- node[above] {$c$} (pm);
  \draw (pm) -- node[above] {$c$} (h0);
  \draw (h0) -- node[above] {$e$} (h1);
  \draw (h1) -- node[above] {$c,e$} (qp);
  \draw (2.05,-.65) -- (2.05,-1.2) -| node[pos=.25,below] {$e$} (h0.south);
  \draw (h0) to[bend left=38] node[above] {$c$} (qp);
  \draw (h0) edge[loop above,looseness=5] node {$a,b$} (h0);
  \draw (h1) edge[loop below,looseness=5] node {$a,b$} (h1);
  \draw (qp) edge[loop right,looseness=5] node {$\Gamma_0$} (qp);
  \draw (qp) -- node[right] {$\bang$} (qm);
  \draw (qm) edge[loop right,looseness=5] node {$\Gamma$} (qm);
  \node[anchor=east,align=right] at (8.85,-2) {All states map to $q_-$ on $\bang$.};
\end{tikzpicture}
\caption{Schematic of $C$.}
\label{fig:construction}
\end{figure}

The state $q_+$ is accepting and $\eta(q_+,y) = q_+$ for every letter $y \in \Gamma_0$ (but not on $\bang$), while $q_-$ is a rejecting sink. In particular, $C$ rejects every word that contains $\bang$. The word
\[
 P=c^m e^2
\]
induces the path from the initial state to $q_+$ shown in Figure~\ref{fig:construction}.

Thus the $m+3$ prefixes of $P$, including the empty prefix and $P$ itself, reach all states other than $q_-$ exactly once.

\begin{lemma}\label{lem:minimal}
Automata $C$ and $A$ are minimal and have index $n=m+4$.
\end{lemma}
\begin{proof}
All states except $q_-$ are reachable along the path labeled by $P$, and $q_-$ is reached by $\bang$. We show pairwise distinguishability in $C$.

For $i<j$, the word $c^{m-j+1}e^2$ is accepted from $p_j$.  The word $c^{m-j+1}$ sends $p_i$ to some state in $Q$, so $e^2$ ends in the rejecting state $h_1$. Furthermore, it is easy to see that for every state $p \in Q$ a word $e^2$ sends $p$ to $h_1$ so it distinguishes every state of $Q$ from each of $h_0,h_1,q_+$. The letter $e$ distinguishes $h_0$ from $h_1$ and the empty word distinguishes $q_+$ from both auxiliary states. Finally, $e^3$ is accepted from every state other than $q_-$, so it distinguishes $q_-$ from all the others.

By the Myhill--Nerode theorem, $C$ is minimal. It is folklore that the complement of the minimal automaton is also a minimal automaton, so the lemma holds.
\end{proof}

\begin{lemma}\label{lem:forward}
If $x\in\mathcal S(D,S)$, then $Px\in W(A)$.
\end{lemma}
\begin{proof}
Let $x\in\mathcal S(D,S)$. Since $P$ reaches $q_+$ and $x\in\{a,b\}^*$, we have $Px\in\Lang(C)$.

Assume for a contradiction that a DFA $B=(Q_B,\Gamma,\theta,b_0,F_B)$ with at most $m+3$ states satisfies $Px\in\Lang(B)\subseteq\Lang(C)$. Consider the state $s=\theta(b_0,\bang)$. For every $v\in\Gamma^*$, the word $\bang v$ is rejected by $C$ and hence by $B$. Therefore $\theta(s,v)\notin F_B$ for every $v\in\Gamma^*$. In particular, no accepting run of $B$ can visit $s$, and at most $m+2$ distinct states occur on any accepting run.

There are $m+3$ prefix positions of $P$. By the pigeonhole principle, two of them reach the same state of $B$. Write $P=uvz$, with $v\neq\varepsilon$, such that $\theta(b_0,u)=\theta(b_0,uv)$. That gives
\[
 uzx\in\Lang(B).
\]
The word $uz$ is of the form $c^r e^t$, where $0\leq r\leq m$, $0\leq t\leq 2$, and $(r,t)\neq(m,2)$. If $r<m$, its $c$-block ends in $Q$ and its at most two $e$'s cannot advance beyond $h_1$. If $r=m$, then $t\leq 1$, and the run likewise ends in $h_0$ or $h_1$. Consequently,
\[
 \eta(p_1,uz)\in Q\cup\{h_0,h_1\}.
\]
If this state lies in $Q$, reading $x$ takes it into $S$, because $x\in\mathcal S(D,S)$. If it is $h_0$ or $h_1$, reading $x$ leaves it unchanged. All of these resulting states are rejecting. Hence $uzx\notin\Lang(C)$, contradicting $\Lang(B)\subseteq\Lang(C)$. By~\eqref{eq:dual}, $Px\in W(A)$.
\end{proof}

\begin{lemma}\label{lem:reverse}
If $w\in W(A)$, then $w=ux$, where $u$ is the shortest prefix of $w$ such that $\eta(p_1,u)=q_+$, and $x\in\mathcal S(D,S)$. 
\end{lemma}
\begin{proof}
Let $w\in W(A)$. By~\eqref{eq:dual}, $C$ accepts $w$, so $w\in\Gamma_0^*$. We first establish three properties of its run in $C$.

\begin{claim}\label{cl:visit-qp}
    There exists a prefix $w'$ of $w$ such that $\eta(p_1,w')=q_+$.
\end{claim}
\begin{proof}
    For the sake of contradiction, assume that the run of $C$ on $w$ does not visit $q_+$. By Proposition~\ref{prop:deletion}, the automaton $C^{(-q_+)}$ has $n-1$ states and $w\in\Lang(C^{(-q_+)})\subseteq\Lang(C)$, which contradicts~\eqref{eq:dual}.
\end{proof}

\begin{claim}\label{cl:visit-h1}
    There exists a prefix $w''$ of $w$ such that $\eta(p_1,w'')=h_1$.
\end{claim}
\begin{proof}
    For the sake of contradiction, assume that the run of $C$ on $w$ does not visit $h_1$. By Proposition~\ref{prop:deletion}, the automaton $C^{(-h_1)}$ has $n-1$ states and $w\in\Lang(C^{(-h_1)})\subseteq\Lang(C)$, again contradicting~\eqref{eq:dual}.
\end{proof}

\begin{claim}\label{cl:no-markers}
    Let $w=w'u$, where $\eta(p_1,w')=q_+$ and $\eta(p_1,w'')\neq q_+$ for every proper prefix $w''$ of $w'$. Then $u\in\{a,b\}^*$.
\end{claim}
\begin{proof}
    Let $M=\{c,e\}$. Suppose there is a letter of $M$ after the first visit to $q_+$. Entering $h_1$ requires reading $e$, and at least one further letter of $M$ is necessary to reach $q_+$ from $h_1$. By Claim~\ref{cl:visit-h1}, the word $w$ therefore contains an $e$ followed by at least two further letters of $M$. Consider the language
 $H=\Gamma_0^* e\,\Gamma_0^* M\,\Gamma_0^* M\,\Gamma_0^*$.

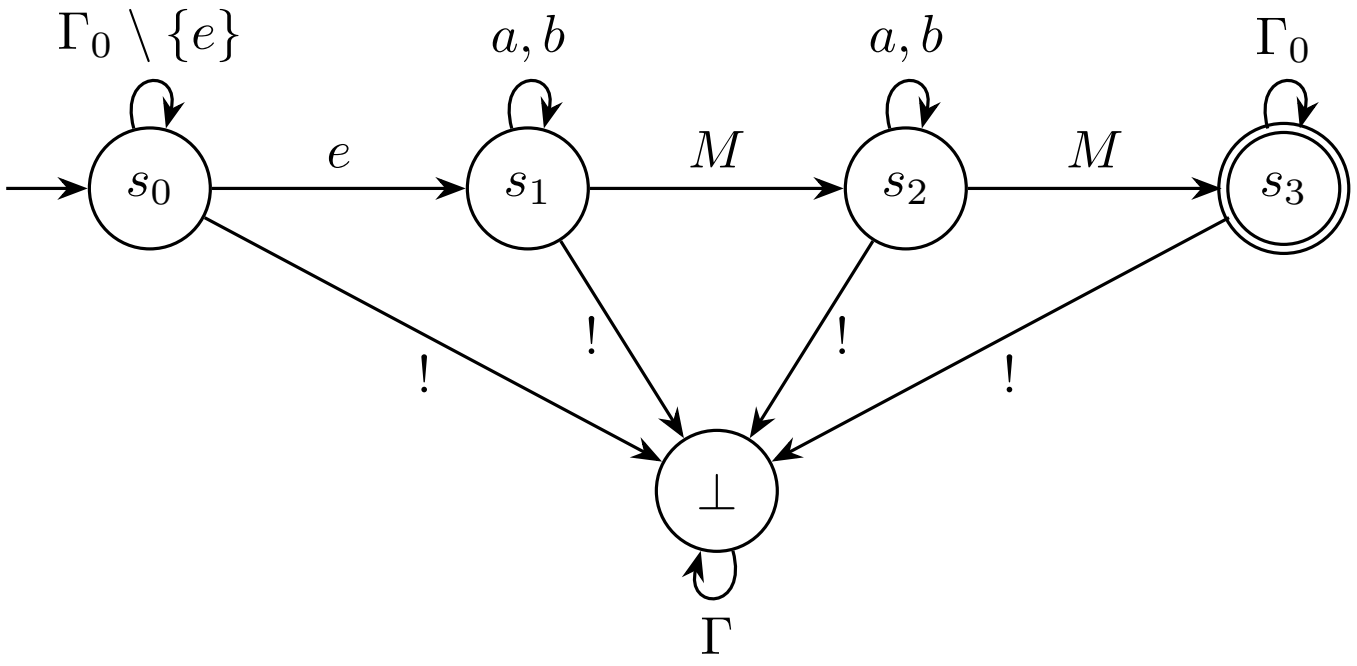
\begin{figure}[ht]
    \centering
\begin{tikzpicture}[
    >=Stealth, ->, semithick,
    st/.style={circle,draw,minimum size=8mm,inner sep=0pt},
    every node/.style={font=\small},
    x=1cm,y=1cm]
  \node[st] (s0) at (0,0) {$s_0$};
  \node[st] (s1) at (2.5,0) {$s_1$};
  \node[st] (s2) at (5,0) {$s_2$};
  \node[st,double,double distance=1.1pt] (s3) at (7.5,0) {$s_3$};
  \node[st] (dead) at (3.75,-2.0) {$\bot$};
  \draw (-.95,0) -- (s0);
  \draw (s0) -- node[above] {$e$} (s1);
  \draw (s1) -- node[above] {$M$} (s2);
  \draw (s2) -- node[above] {$M$} (s3);
  \draw (s0) edge[loop above,looseness=5] node {$\Gamma_0\setminus\{e\}$} (s0);
  \draw (s1) edge[loop above,looseness=5] node {$a,b$} (s1);
  \draw (s2) edge[loop above,looseness=5] node {$a,b$} (s2);
  \draw (s3) edge[loop above,looseness=5] node {$\Gamma_0$} (s3);
  \foreach \s/\side in {s0/below,s1/left,s2/right,s3/below}{
    \draw (\s) -- node[\side,pos=.48] {$\bang$} (dead);
  }
  \draw (dead) edge[loop below,looseness=5] node {$\Gamma$} (dead);
\end{tikzpicture}
    \caption{The automaton $A_H$ accepting the language $H$.}
    \label{fig:h_acceptor}
\end{figure}
A complete five-state DFA $A_H$ that recognizes $H$ is depicted in Figure~\ref{fig:h_acceptor}. Moreover, $H\subseteq\Lang(C)$. Indeed, from every state other than $q_-$, reading $e$ places the run in $\{h_0,h_1,q_+\}$. On these states $a,b$ are self-loops, and any two additional letters from $M$ suffice to reach $q_+$. All remaining letters in $\Gamma_0$ preserve $q_+$. Since $m\geq2$, we have $5<n$, and $w\in\Lang(A_H)\subseteq\Lang(C)$ contradicts~\eqref{eq:dual}.
\end{proof}

To finish the proof of the lemma, set $w=ux$, where $u$ is the shortest prefix of $w$ reaching $q_+$. By Claims~\ref{cl:visit-qp} and~\ref{cl:no-markers}, $x\in\{a,b\}^*$. The last letter of $u$ is in $\{c,e\}$, so $x$ is the longest binary suffix of $w$.

Suppose $\delta(Q,x)\nsubseteq S$. Choose $p\in Q$ with $\delta(p,x)\in Q\setminus S$. Construct a DFA $B_p$ from $C$ by deleting $q_+$ and redirecting every transition from a remaining state into $q_+$ to $p$, leaving all other transitions unchanged and restricting the accepting set to the remaining states. Then $B_p$ has $n-1$ states and
\[
 \Lang(B_p)\subseteq\Lang(C).
\]
To verify the inclusion, both automata reject words containing $\bang$. On any word over $\Gamma_0$, their runs agree until the run of $C$ first enters $q_+$. If they never diverge, acceptance agrees. If they diverge, $C$ accepts the word because $q_+$ is absorbing on $\Gamma_0$. This proves the inclusion.

On input $u$, the run of $B_p$ reaches $p$. Reading $x$ then simulates $D$ and reaches $\delta(p,x)\in Q\setminus S$, an accepting state. Thus $w=ux\in\Lang(B_p)$, contrary to~\eqref{eq:dual}. Therefore $\delta(Q,x)\subseteq S$, as required.
\end{proof}

\begin{proof}[Proof of Theorem~\ref{thm:main}]
Lemmas~\ref{lem:forward} and~\ref{lem:reverse} give
\[
 P\mathcal S(D,S)\subseteq W(A),\qquad
 W(A)\subseteq\Gamma_0^*\mathcal S(D,S).
\]
In particular,
\[
 \mathcal S(D,S)\neq\varnothing
 \iff W(A)\neq\varnothing
 \iff A\text{ is prime}.
\]
The construction uses $m+4$ states over the fixed alphabet $\Gamma$, and its transition table is computable in polynomial time. By Lemma~\ref{lem:minimal}, the output is minimal. The \PSPACE-hardness of binary \SYNC{} now proves the theorem.
\end{proof}

\section{A consequence for shortest witnesses}
The correspondence above also transfers lower bounds on the length of words mapping the full state set into a designated subset.

\begin{corollary}\label{cor:length}
Suppose $\mathcal S(D,S)\neq\varnothing$, and let $\ell$ be the length of a shortest word in $\mathcal S(D,S)$. For the constructed automaton $A$,
\[
 \min\{|w|:w\in W(A)\}=\ell+m+2.
\]
\end{corollary}
\begin{proof}
Lemma~\ref{lem:forward} gives the upper bound because $|P|=m+2$.

For the lower bound, take any $w\in W(A)$. Every state in $R\setminus\{q_-\}$ must occur on its run in $C$. Otherwise, there exists a state $q\in R\setminus\{p_1,q_-\}$ that is not visited. By Proposition~\ref{prop:deletion}, the automaton $C^{(-q)}$ has $n-1$ states and $w\in\Lang(C^{(-q)})\subseteq\Lang(C)$, contradicting~\eqref{eq:dual}.

Write $w=ux$ as in Lemma~\ref{lem:reverse}. Once the run enters $q_+$, it stays there, so all $m+3$ states of $R\setminus\{q_-\}$ must already have been visited by the end of $u$. Hence $|u|\geq m+2$. Also, $x\in\mathcal S(D,S)$ implies $|x|\geq\ell$. Consequently, $|w|\geq m+2+\ell$.
\end{proof}

\paragraph{Use of Artificial Intelligence.}
OpenAI's ChatGPT was used as an interactive research assistant. The author proposed synchronization problems as a source of hardness reductions for DFA primality. ChatGPT assisted in developing and refining the reduction and its proof, searching the literature, and preparing the initial LaTeX manuscript. The author takes full responsibility for the correctness and originality of the presented results.

\bibliographystyle{plainurl}
\bibliography{sample}

@article{KM15,
  author    = {Orna Kupferman and Jonathan Mosheiff},
  title     = {Prime Languages},
  journal   = {Information and Computation},
  volume    = {240},
  pages     = {90--107},
  year      = {2015},
  doi       = {10.1016/j.ic.2014.09.010}
}

@inproceedings{S26,
  author    = {Daniel Alexander Spenner},
  title     = {Deciding {DFA}-Primality Is {NP}-Hard},
  booktitle = {ICALP 2026},
  series    = {LIPIcs},
  volume    = {374},
  pages     = {192:1--192:16},
  year      = {2026},
  doi       = {10.4230/LIPIcs.ICALP.2026.192}
}

@inproceedings{BerlinkovFS2018,
  author    = {Mikhail V. Berlinkov and
               Robert Ferens and
               Marek Szyku{\l}a},
  title     = {Complexity of Preimage Problems for
               Deterministic Finite Automata},
  booktitle = {MFCS 2018},
  series    = {LIPIcs},
  volume    = {117},
  pages     = {32:1--32:14},
  year      = {2018},
  doi       = {10.4230/LIPIcs.MFCS.2018.32}
}

\end{document}